\documentclass[atmp,nocrop,noinfo]{ipart_v1}
\Year{2026}
\firstpage{1}
\renewcommand{\jourinf}{Calabi-Yau at 50: Legacy and Future}

\renewcommand{\copyrightnotice}{%
  \vbox to\headheight{\vfil\fontsize{8}{9.5}\selectfont
    \hbox{ADV.~THEOR.~MATH.~PHYS.}\hbox{\jourinf}}}

\usepackage[T1]{fontenc}
\usepackage[utf8]{inputenc}
\usepackage[english]{babel}
\usepackage{lmodern}

\usepackage{amsmath,amssymb,amsfonts,mathtools,array,multirow,graphicx,bm}
\usepackage[dvipsnames]{xcolor}
\usepackage{eso-pic}

\hypersetup{hidelinks,
pdftitle={Machine Learning and Toric Calabi-Yau 3-folds: Volumes, Coamoeba and Brane Tilings},
pdfauthor={Rak-Kyeong Seong}}

\numberwithin{equation}{section}
\theoremstyle{plain}
\let\clsqed\qed
\let\qed\relax
\let\proof\relax

\newcommand{\be}{\begin{equation}}
\newcommand{\ee}{\end{equation}}
\newcommand{\beq}{\begin{equation}}
\newcommand{\beql}[1]{\begin{equation}\label{#1}}
\newcommand{\eeq}{\end{equation}}
\newcommand{\ba}{\begin{array}}
\newcommand{\ea}{\end{array}}
\newcommand{\bea}{\begin{eqnarray}}
\newcommand{\beal}[1]{\begin{eqnarray}\label{#1}}
\newcommand{\eea}{\end{eqnarray}}
\newcommand{\ben}{\begin{enumerate}}
\newcommand{\een}{\end{enumerate}}
\newcommand{\bean}{\begin{eqnarray*}}
\newcommand{\eean}{\end{eqnarray*}}
\newcommand{\eref}[1]{(\ref{#1})}
\newcommand{\sref}[1]{\S\ref{#1}}
\newcommand{\tref}[1]{Table~\ref{#1}}

\newcommand{\fref}[1]{Figure \ref{#1}}
\newcommand{\btab}[1]{\begin{tabular}{#1}}
\newcommand{\etab}{\end{tabular}}

\newcommand{\comment}[1]{}

\newcommand{\ud}{\mathrm{d}}

\def\theequation{\thesection.\arabic{equation}}

\newenvironment{proof}[1][Proof]{\begin{trivlist}
\item[\hskip \labelsep {\bfseries #1}]}{\end{trivlist}}

\newcommand{\qed}{\nobreak \ifvmode \relax \else
      \ifdim\lastskip<1.5em \hskip-\lastskip
      \hskip1.5em plus0em minus0.5em \fi \nobreak
      \vrule height0.75em width0.5em depth0.25em\fi}

\newcommand{\Tr}{\text{Tr}}

\definecolor{darkspringgreen}{rgb}{0.09, 0.45, 0.27}
\definecolor{forestgreen}{rgb}{0.13, 0.55, 0.13}

\let\qed\clsqed
\makeatletter
\renewenvironment{proof}[1][\proofname]{\par\pushQED{\qed}\normalfont\topsep6\p@\@plus6\p@\relax
  \trivlist\item[\hskip\labelsep\itshape #1\@addpunct{.}]\ignorespaces}{\popQED\endtrivlist\@endpefalse}
\makeatother
\renewcommand{\fref}[1]{Figure~\ref{#1}}

\newcommand{\eqshift}[1]{\hspace*{#1}}

\renewcommand{\clearemptydoublepage}{\clearpage}

\begin{document}

\AddToShipoutPictureFG*{%
  \AtPageUpperLeft{%
    \put(\LenToUnit{\dimexpr\paperwidth-20mm\relax},%
         \LenToUnit{-15mm}){%
      \makebox(0,0)[rt]{\normalfont\small UNIST-MTH-26-RS-09}%
    }%
  }%
}

\title[Machine Learning and Toric Calabi-Yau 3-folds]{Machine Learning and\texorpdfstring{\\}{ } Toric Calabi-Yau 3-folds:\texorpdfstring{\\}{ } Volumes, Coamoeba and Brane Tilings}

\author[Seong]{Rak-Kyeong Seong}
\dedicatory{Based on an invited talk at ``Calabi-Yau at 50: Legacy and Future,''\\
Tsinghua University and BIMSA, September 2026.}

\begin{abstract}
We review applications of machine learning techniques
to the study of toric Calabi-Yau 3-folds and their associated $4d$ $\mathcal{N}=1$ supersymmetric quiver gauge theories given by brane tilings.
We discuss regression and convolutional neural networks (CNNs) for predicting the minimum volumes of Sasaki-Einstein base manifolds and the corresponding central charges.
The use of regularization techniques yields interpretable approximate expressions for the minimum volume in terms of a small number of features of the toric diagram associated with the toric Calabi-Yau 3-fold.
For the cone over the zeroth Hirzebruch surface $F_0$, unsupervised machine learning organizes coamoeba of the Calabi-Yau mirror curve into phase diagrams whose clusters are associated with known toric phases of $4d$ $\mathcal{N}=1$ theories.
A conditional variational autoencoder (CVAE) extends this analysis by generating coamoeba as the complex structure moduli vary, which allows for the construction of near-continuous phase diagrams and the tracing of phase paths across phase transitions associated with Seiberg duality.
\end{abstract}

\maketitle

\section{Introduction}\label{sintro}

Fifty years ago,
Yau's proof of the Calabi conjecture \cite{Yau:1977ms, Yau:1978cfy} established the existence of Ricci-flat K\"ahler metrics on compact K\"ahler manifolds with vanishing first Chern class.
These \textit{Calabi-Yau manifolds} soon became central to string theory.
Among the many directions that grew out of this connection is the study of non-compact Calabi-Yau 3-folds probed by D3-branes.
When these Calabi-Yau 3-folds are \textit{toric}, they are characterized by convex lattice polygons $\Delta$,
which we refer to as \textit{toric diagrams} \cite{fulton1993introduction,cox2011toric}.
The worldvolume theories of stacks of $N$ D3-branes probing toric Calabi-Yau 3-folds form a large family of $4d$ $\mathcal{N}=1$ supersymmetric quiver gauge theories, which can be encoded by bipartite graphs on a 2-torus known as \textit{brane tilings} \cite{Franco:2005rj, Hanany:2005ve, Franco:2005sm, Kennaway:2007tq}.

For a non-compact toric Calabi-Yau 3-fold,
the Reeb vector and volume of its base Sasaki-Einstein 5-manifold $Y$ are determined by \textit{volume minimization} \cite{Martelli:2005tp, Martelli:2006yb}.
Under the AdS/CFT correspondence, the minimum volume of $Y$ is inversely proportional to the central charge $a$ of the corresponding $4d$ $\mathcal{N}=1$ superconformal field theory.
Volume minimization is therefore the geometric counterpart of $a$-maximization \cite{Intriligator:2003jj, Butti:2005vn}.
In the mirror description, the Calabi-Yau geometry is specified by a holomorphic curve defined by the Newton polynomial of the toric diagram corresponding to the original Calabi-Yau 3-fold.
This holomorphic curve is also referred to as the \textit{mirror curve} of the toric Calabi-Yau 3-fold \cite{Hori:2000kt}.

The angular projection of this curve onto a 2-torus $T^2$ defines what is known as the \textit{coamoeba} \cite{Feng:2005gw}, whose skeleton graph encodes the corresponding brane tiling.
Varying the complex structure moduli of the mirror curve deforms the coamoeba and can result in transitions between brane tilings associated with distinct \textit{toric phases} of the corresponding $4d$ $\mathcal{N}=1$ theories.
These toric phases are related by Seiberg duality \cite{Seiberg:1994pq, Feng:2001bn},
which is realized by local mutations on quadrilateral faces of the brane tilings, known as urban renewal or spider moves \cite{kenyon2000treesmatchings}.

Machine learning provides computational tools for investigating these toric Calabi-Yau 3-folds and the corresponding $4d$ $\mathcal{N}=1$ theories.
Since the pioneering applications of machine learning techniques to string theory and Calabi-Yau geometry in 2017 \cite{He:2017aed, Krefl:2017yox, Ruehle:2017mzq, Carifio:2017bov, Ruehle:2020jrk}, this approach has developed into an active area of research.
In this article, we review four works applying machine learning to the computation of Sasaki-Einstein volumes and the study of toric phases
of $4d$ $\mathcal{N}=1$ theories of toric Calabi-Yau 3-folds:
\begin{itemize}

\item In \cite{Krefl:2017yox}, a regression model based on the numbers of interior lattice points, boundary lattice points, and vertices of
the toric diagram was combined with a convolutional neural network (CNN) taking the toric diagram as input.
Once trained, the resulting model predicted the minimum volume of the Sasaki-Einstein base for a large family of toric Calabi-Yau 3-folds without performing volume minimization for each prediction.
This study was among the first applications of machine learning to Calabi-Yau geometry and the associated $4d$ $\mathcal{N}=1$ supersymmetric gauge theories realized in string theory.

\item The analysis of \cite{Krefl:2017yox} was extended in \cite{Choi:2023rqg} by incorporating regularization techniques into polynomial and logarithmic regression.
This approach yielded interpretable approximate expressions for the inverse minimum volume in terms of features of the toric diagram.

\item In \cite{Seong:2023njx}, we applied unsupervised machine learning techniques including principal component analysis (PCA) and
$t$-distributed stochastic neighbor embedding ($t$-SNE)
in order to study coamoeba of the mirror curve associated with the cone over the zeroth Hirzebruch surface $F_0$.
These methods provided lower-dimensional representations of the space of coamoeba, which we interpreted as a phase diagram for the
corresponding $4d$ $\mathcal{N}=1$ theories. The clusters of coamoeba in the phase diagram were associated with the toric phases of $F_0$.

\item In \cite{Seong:2024wkt}, a conditional variational autoencoder (CVAE) was trained to generate coamoeba of $F_0$ corresponding to specific values of the complex structure moduli of the mirror curve.
The model generated coamoeba at previously unseen values of these complex structure moduli.
This enabled a near-continuous reconstruction of the phase diagram for $F_0$.

\end{itemize}

Together, these studies illustrate how machine learning can be used to study toric Calabi-Yau 3-folds 
and explore toric phases of the associated $4d$ $\mathcal{N}=1$ gauge theories.
The machine learning models of \cite{Krefl:2017yox, Choi:2023rqg} predict minimum volumes
from features of the toric diagram.
The coamoeba studies of \cite{Seong:2023njx, Seong:2024wkt} investigate how the coamoeba and associated toric phases vary with the complex structure moduli of the mirror curve, while keeping the
toric diagram and hence the underlying toric Calabi-Yau 3-fold fixed.
The present article provides an exposition of these works.

The article is organized as follows.
Section \sref{sback} reviews toric Calabi-Yau 3-folds, brane tilings and coamoeba, 
and section \sref{svol} reviews volume minimization and the machine
learning approaches to predicting minimum volumes developed in
\cite{Krefl:2017yox, Choi:2023rqg}.
Section \sref{scoam} discusses the unsupervised machine learning methods
and generative models used to study coamoeba in \cite{Seong:2023njx, Seong:2024wkt}.
We conclude in section \sref{sconc} with a discussion and an outlook.
\\

\section{Toric Calabi-Yau 3-folds, brane tilings and coamoebae}\label{sback}

\subsection{Toric Calabi-Yau 3-folds and Sasaki-Einstein manifolds}\label{sbacka}

We consider non-compact toric Calabi-Yau 3-folds $\mathcal{X}$
characterized by toric diagrams $\Delta$, which are convex lattice polygons in $\mathbb{Z}^2$.
The toric diagram is defined up to $GL(2,\mathbb{Z})$ transformations and lattice translations.
The metric on $\mathcal{X}$ takes the following form
\cite{Martelli:2005tp, Martelli:2006yb},
\beal{es02a01}
\ud s^2(\mathcal{X}) = \ud r^2 + r^2 \, \ud s^2(Y) ~,~
\eea
where $r$ is the radial coordinate and $Y$ is the Sasaki-Einstein 5-manifold forming the base of the Calabi-Yau cone.

A stack of $N$ D3-branes probing the toric Calabi-Yau 3-fold $\mathcal{X}$ gives rise to a $4d$ $\mathcal{N}=1$ supersymmetric quiver gauge theory on its worldvolume \cite{Klebanov:1998hh, Feng:2000mi, Feng:2001xr}.
At low energies, this theory flows to a superconformal fixed point,
whose holographic dual is Type IIB string theory on
$\mathrm{AdS}_5 \times Y$ \cite{Maldacena:1997re, Morrison:1998cs}.
For the coamoeba studies reviewed below, we focus on the cone over the zeroth Hirzebruch surface $F_0$.
Its toric diagram has vertices $(\pm 1,0)$ and $(0,\pm 1)$ and a single interior lattice point at $(0,0)$
as shown in \fref{f_fig02}(a).
\\

\subsection{Brane tilings and toric phases}\label{sbackb}

T-duality along the $(46)$ directions, which parametrize a 2-torus $T^2$, 
maps the D3-branes to D5-branes extended along the $(012346)$ directions.
The D5-branes are suspended from an NS5-brane that extends along $(0123)$ and wraps a holomorphic curve $\Sigma$ in the $(4567)$ directions.
The resulting Type IIB brane configuration is summarized in \tref{t_brane}.

\begin{figure}[ht!]
\centering
\resizebox{1\hsize}{!}{
\includegraphics[height=5cm]{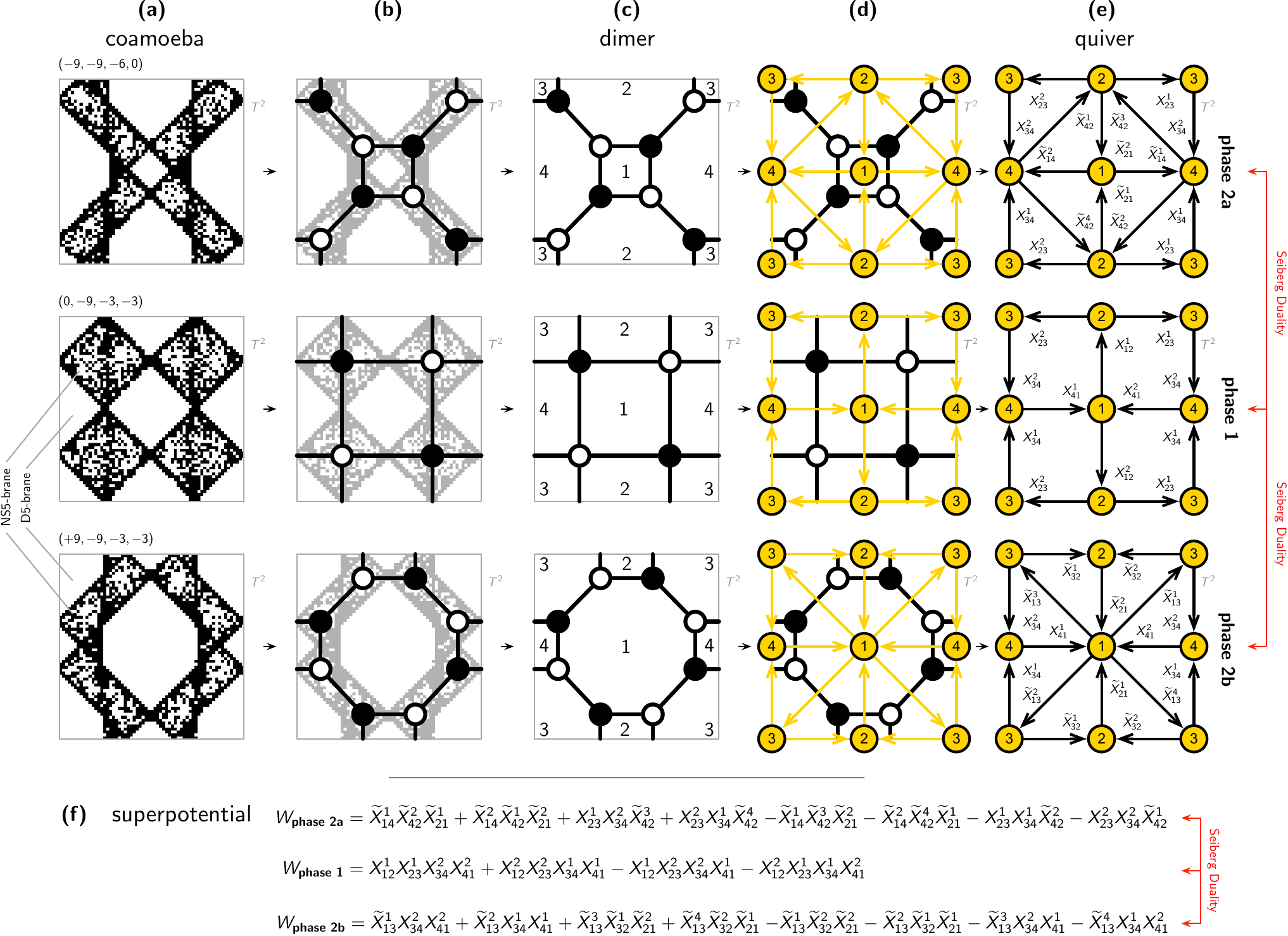}
}
\caption{
(a) Coamoeba of $F_0$ for three choices of the complex structure moduli $(c_{11},c_{12},c_{21},c_{22})$.
The dark regions correspond to the actual location of the mirror curve on $T^2$. The skeleton graphs of the coamoeba, which define the brane tilings,
are shown in (b)--(c), the periodic quivers in (d)--(e), and the superpotentials in (f).
The configuration labelled phase 1 realizes toric phase I, while those labelled phases 2a and 2b are equivalent realizations
of toric phase II, which is related to phase I by Seiberg duality. 
}
\label{f_fig01}
\end{figure}

This brane configuration is represented by a bipartite periodic graph on $T^2$ known as a \textit{brane tiling} \cite{Franco:2005rj, Hanany:2005ve}
or \textit{dimer model} \cite{Kenyon:2003uj}.
Each face of the brane tiling corresponds to a gauge group $U(N)_i$ with $i = 1,\ldots,G$ while each edge represents a chiral field $X_{ij}$
transforming in the bifundamental representation of the gauge groups associated with the adjacent faces.
White and black nodes encode positive and negative terms
$\pm \Tr(X_{ij}X_{jk}\cdots X_{li})$ in the superpotential $W$, respectively.
The chiral fields in each superpotential term are ordered clockwise around white nodes and anti-clockwise around black nodes \cite{Franco:2005rj, Hanany:2005ve}.
The dual graph of the brane tiling defines the \textit{periodic quiver} on $T^2$ as illustrated in \fref{f_fig01}(d) and (e).

\begin{table}[ht!]
\centering
\setlength{\belowcaptionskip}{0pt}
\begin{tabular}{|c|cccc|cccc|cc|}
\hline
\; & $0$ & $1$ & $2$ & $3$ & $4$ & $5$ & $6$ & $7$ & $8$ & $9$ \\
\hline\hline
D5 & $\times$ & $\times$ & $\times$ & $\times$
   & $\times$ & $\cdot$ & $\times$ & $\cdot$
   & $\cdot$ & $\cdot$ \\
NS5 & $\times$ & $\times$ & $\times$ & $\times$
    & \multicolumn{4}{c|}{--- $\Sigma$ ---}
    & $\cdot$ & $\cdot$ \\
\hline
\end{tabular}
\vspace{\abovecaptionskip}
\caption{
Brane configuration associated with a brane tiling.
The NS5-brane wraps the holomorphic curve $\Sigma$ in the $(4567)$ directions.
}
\label{t_brane}
\end{table}

Distinct brane tilings corresponding to the same toric Calabi-Yau 3-fold $\mathcal{X}$ can encode different \textit{toric phases} of the associated $4d$ $\mathcal{N}=1$ gauge theory \cite{Feng:2000mi, Feng:2001xr, Feng:2001bn, Beasley:2001zp, Feng:2002zw}.
These toric phases are related by \textit{Seiberg duality} \cite{Seiberg:1994pq}.
Between toric phases, Seiberg duality is realized by a local deformation of quadrilateral faces in the corresponding brane tilings
known as \textit{urban renewal} or \textit{spider moves} \cite{kenyon2000treesmatchings, Franco:2005sm, Goncharov:2011hp}.

For the cone over $F_0$, the two toric phases are illustrated in \fref{f_fig01}.
Toric phase I has $G = 4$ gauge groups, $n_\chi = 8$ chiral fields, and $n_W = 4$ quartic superpotential terms.
Toric phase II has the same number of gauge groups with $n_\chi = 12$ chiral fields and $n_W = 8$ cubic superpotential terms.
\fref{f_fig01}(b) and (c) illustrate the spider move that relates the corresponding brane tilings.
\\

\subsection{Mirror curves and coamoebae}\label{sbackc}

The holomorphic curve $\Sigma$ wrapped by the NS5-brane is also known as the \textit{mirror curve} associated with the toric Calabi-Yau 3-fold $\mathcal{X}$ \cite{Hori:2000kt}.
It is defined by,
\beal{es02a02}
\Sigma ~:~ P(x,y)
= \sum_{(n_x,n_y)\in\Delta}
c_{(n_x,n_y)} \, x^{n_x} y^{n_y} = 0 ~,~
\eea
where $P(x,y)$ is the \textit{Newton polynomial} in $x,y\in\mathbb{C}^*$ with one monomial for each lattice point of $\Delta$.
Writing $I$ and $E$ for the numbers of interior and boundary lattice points, respectively, the polynomial has $I+E$ complex coefficients $c_{(n_x,n_y)}\in\mathbb{C}^*$ that correspond to the complex structure moduli.
Rescalings of $x$ and $y$, together with an overall rescaling of $P$, leave $I+E-3$ independent complex structure moduli.

The geometry of $\Sigma$ can be visualized through its logarithmic and angular projections.
Writing $x=r_xe^{i\theta_x}$ and $y=r_ye^{i\theta_y}$, these maps are defined by,
\beal{es02a02b}
\operatorname{log}(x,y)=(\log r_x,\log r_y)\in\mathbb{R}^2
~,~
\operatorname{arg}(x,y)=(\theta_x,\theta_y)\in T^2
~.~
\eea
The images of $\Sigma$ under these maps are known as the \textit{amoeba} and the \textit{coamoeba}, respectively \cite{Kenyon:2003uj, Feng:2005gw}.

The coamoeba connects this description of the mirror curve to the
brane configuration discussed above given that the angular coordinates $(\theta_x,\theta_y)$ parametrize the $(46)$ torus $T^2$ in \tref{t_brane}.
The NS5-brane wrapping $\Sigma$ is represented by the dark regions while the D5-branes occupy the complementary white regions of the coamoeba projection on $T^2$ as illustrated in \fref{f_fig01}(a).

The coamoeba admits a \textit{skeleton graph} 
which can be identified with the bipartite graph constituting the corresponding brane tiling.
The graph vertices lie within the dark regions of the coamoeba projection on $T^2$
while its faces correspond to the white regions. 
Varying the complex structure moduli deforms the coamoeba
and can induce transitions in the corresponding skeleton graph and associated brane tiling,
giving rise to toric phases related by Seiberg duality.

For the cone over $F_0$, the Newton polynomial can be written as follows \cite{Seong:2023njx, Seong:2024wkt},
\beal{es02a03}
P(x,y)
= \left(x+\frac{1}{x}\right)
+ c_1\left(y+\frac{1}{y}\right)+c_2 ~,~
\eea
where $c_a=c_{a1}+ic_{a2}\in\mathbb{C}^*$ with $a=1,2$.
We refer to the real vector $\mathbf{c}=(c_{11},c_{12},c_{21},c_{22})$ as the \textit{label} of the corresponding coamoeba.
The configurations shown in \fref{f_fig01}(a) have labels $(-9,-9,-6,0)$, $(0,-9,-3,-3)$ and $(+9,-9,-3,-3)$ 
corresponding to phases 2a, 1 and 2b, respectively \cite{Seong:2023njx, Seong:2024wkt}.
Phase 1 realizes toric phase I
while phases 2a and 2b give equivalent realizations of toric phase II of $F_0$.
Within the parameter range studied in \cite{Seong:2023njx}, the unsupervised machine learning analysis provides evidence that
toric phase I, associated with phase 1, occurs at $c_{11}=0$,
while toric phase II, corresponding to phases 2a and 2b, occurs
at $c_{11}<0$ and $c_{11}>0$, respectively, as discussed in detail in
section~\sref{scoamc}.
\\

\section{Machine Learning the Minimum Volume}\label{svol}

\subsection{Volume Minimization and the AdS/CFT Correspondence}\label{svola}

The \textit{mesonic moduli space} $\mathcal{M}^{\mathrm{mes}}$ \cite{Feng:2000mi, Forcella:2008bb, Forcella:2008eh} of the $4d$ $\mathcal{N}=1$ gauge theory describes the branch of supersymmetric vacua parametrized by vacuum expectation values of mesonic gauge invariant operators.
For the abelian $4d$ $\mathcal{N}=1$ theory on a single D3-brane with $N=1$ and gauge group factors $U(1)_i$,
the mesonic moduli space is identified with the probed toric Calabi-Yau 3-fold, $\mathcal{M}^{\mathrm{mes}}\simeq\mathcal{X}$
\cite{Feng:2000mi, Feng:2001xr}.

The \textit{Hilbert series} $g(t_i;\mathcal{X})$ \cite{Benvenuti:2006qr, Feng:2007ur, Butti:2007jv, Hanany:2007zz} 
of the mesonic moduli space $\mathcal{M}^{\mathrm{mes}}$
is the generating function for mesonic gauge invariant operators of the abelian
$4d$ $\mathcal{N}=1$ theory,
which are counted modulo $F$-term relations.
Here, the fugacities $t_i$ keep track of charges
under the global symmetry of the $4d$ $\mathcal{N}=1$ theory.
We use this Hilbert series to determine
the volume of the Sasaki-Einstein base manifold $Y$
corresponding to the toric Calabi-Yau 3-fold.

Let $A$ denote the Euclidean area of $\Delta$.
For a triangulation of $\Delta$ into $2A$ unit triangles $\Delta_i$ of area $1/2$, 
the Hilbert series takes the following form
\cite{Martelli:2005tp, Martelli:2006yb, Benvenuti:2006qr},
\beal{es03a01}
g(t_i; \mathcal{X}) = \sum_{i=1}^{2A} \prod_{j=1}^{3}
\frac{1}{1-\mathbf{t}^{-\mathbf{u}_{i,j}}} ~,~
\eea
where $\mathbf{u}_{i,j} \in \mathbb{Z}^3$ is the primitive outer normal
to the edge $j$ of $\Delta_i$, 
which is normal to the plane spanned by the origin and the two endpoints $\mathbf{v} = (x, y, 1)$ of the edge.
Furthermore, we have $\mathbf{t}^{-\mathbf{u}_{i,j}} = \prod_{a} t_a^{-\mathbf{u}_{i,j}(a)}$
such that the inward normals $-\mathbf{u}_{i,j}$ generate the dual cone of the cone over $\Delta_i$ \cite{fulton1993introduction, cox2011toric}.

The volume function for the Sasaki-Einstein base manifold $Y$ normalized by
$\text{vol}[S^5] = \pi^3$ is then given by \cite{Martelli:2005tp, Martelli:2006yb},
\beal{es03a02}
V(b_i; Y) = \frac{\text{vol}[Y]}{\text{vol}[S^5]}
= \lim_{\mu \rightarrow 0} \mu^3
g(t_i = \exp[-\mu b_i]; \mathcal{X}) ~,~
\eea
where $b_i$ are the components of the \textit{Reeb vector} $\mathbf{b} = (b_1, b_2, b_3)$, which lies in the interior of the cone over $\Delta$ and satisfies $b_3 = 3$ \cite{Martelli:2005tp, Martelli:2006yb}.

\begin{figure}[ht!!]
\begin{center}
\resizebox{0.72\hsize}{!}{%
\includegraphics[height=5cm]{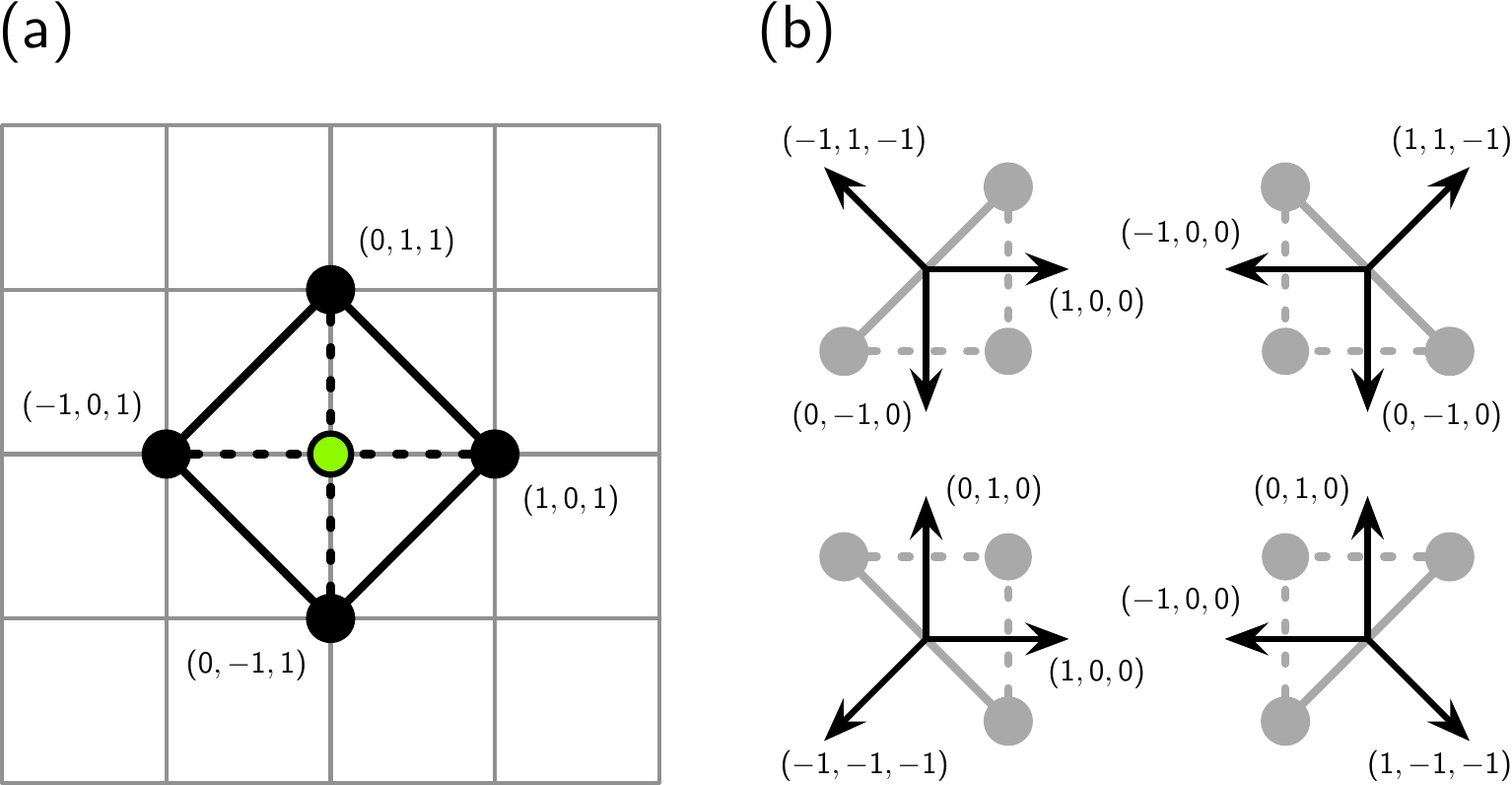}%
}
\caption{
(a) The triangulated toric diagram of the cone over $F_0$, and (b) the outer normal vectors $\mathbf{u}_{i,j}$ for each unit triangle $\Delta_i$ \cite{Choi:2023rqg}.
\label{f_fig02}}
 \end{center}
 \end{figure}

For $F_0$, the triangulation and the outer normals in \fref{f_fig02} give 
the following volume function \cite{Choi:2023rqg},
\beal{es03a03}
&& \eqshift{0.7cm}
V(b_i; F_0)
= \frac{24}{
(b_1 - b_2 - 3)(b_1 - b_2 + 3)
(b_1 + b_2 - 3)(b_1 + b_2 + 3)}
~.~ 
\eea
\textit{Volume minimization} \cite{Martelli:2005tp, Martelli:2006yb} gives, 
\beal{es03a03b}
&& \eqshift{0.7cm}
V_{\min} = \min_{b_i \,|\, b_3 = 3} V(b_i; F_0)
= \frac{8}{27} \simeq 0.29630 ~,~
\eea
where the minimum is at $b_1^* = b_2^* = 0$.

The superconformal $U(1)_R$ charges of the $4d$ $\mathcal{N}=1$ theory 
are determined by \textit{$a$-maximization} \cite{Intriligator:2003jj, Butti:2005vn}.
Here,
the trial $a$-function given by,
\beal{es03a03bb}
a(R; Y) = \frac{3}{32} (3\, \text{Tr} R^3 - \text{Tr} R)~,~
\eea
is maximized 
over trial $U(1)_R$ charges $R$.
The value at the maximum is the central charge $a$, 
which under the AdS/CFT correspondence is 
inversely proportional to the volume of 
the Sasaki-Einstein base manifold $Y$ 
as follows,
\beal{es03a04}
a = \frac{N^2}{4 V_{\min}} ~,~
\eea
where $V_{\min} = \min_{b_i | b_3 = 3} V(b_i; Y)$.
\\

\subsection{Regression and Convolutional Neural Networks}\label{svolb}

In \cite{Krefl:2017yox}, regression and convolutional neural networks (CNNs) were used to predict the minimum volume of a Sasaki-Einstein
base manifold $Y$ from the toric diagram of the associated toric Calabi-Yau 3-fold.
With the inverse minimum volume as the target output, $y = 1/V_{\min}$, the features for the regression model were taken to be $f_1 = I$, $f_2 = E$ and $f_3 = V$, corresponding to the numbers of internal lattice points, boundary lattice points and vertices of $\Delta$, respectively.
For the CNN, the re-centered toric diagram was represented by a $9 \times 9$ matrix $\mathcal{D}$ with entries $1$ at the vertices of $\Delta$ and $0$ otherwise.

The dataset was constructed by successively cutting corners from a lattice square of side length 5 corresponding to the
toric diagram of the abelian orbifold of the conifold of the form $\mathcal{C} / \mathbb{Z}_5 \times \mathbb{Z}_5$.
This procedure produced 187389 toric diagrams of which 15151 are distinct under $GL(2,\mathbb{Z})$ transformations.
After removing 4 cases with much larger values of $y$, the remaining 15147 diagrams were divided into a training set (75\%) and a test set (25\%).

The \textit{second-order multiple linear regression} of \cite{Krefl:2017yox} takes, 
in the notation of \cite{Choi:2023rqg}, the following form,
\beal{es03a05}
&& \hat{y} = F(x_a)
= \beta_0 + \sum_{a=1}^{9} \beta_a x_a ~,~ 
\eea
where 
\beal{es03a05b}
&& x_a \in
\{ f_1, f_2, f_3, f_1 f_2, f_1 f_3, f_2 f_3,
f_1^2, f_2^2, f_3^2 \}
~,~
\eea
and
the coefficients $\beta_0$ and $\beta_a$ are fitted by minimizing the mean squared error on the training set.
The relative error in the predicted minimum volume $1/\hat{y}$ is defined as $\epsilon = 1 - y/\hat{y}$.
On the test set, its absolute value has mean $\langle |\epsilon| \rangle \simeq 2.2\%$ and standard deviation $1.7\%$.

\begin{figure}[ht!!]
\begin{center}
\resizebox{0.65\hsize}{!}{%
\includegraphics[height=5cm]{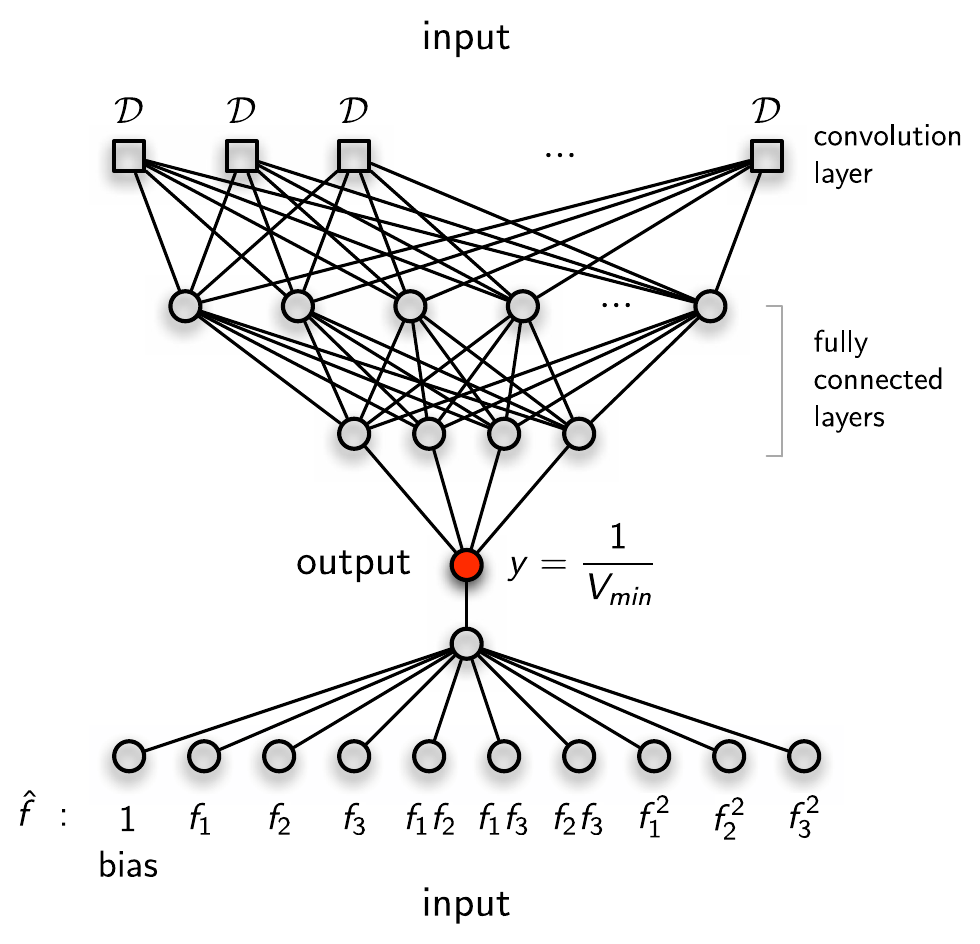}%
}
\caption{
The wide and deep model for predicting the inverse minimum volume $y = 1/V_{\min}$.
The matrix representation $\mathcal{D}$ of the toric diagram is processed by a convolutional layer and two fully connected layers.
The resulting outputs are combined with the regression on the features $\hat{f} = (1, f_1, f_2, f_3, f_1 f_2, \dots, f_3^2)$ in \eref{es03a05} \cite{Krefl:2017yox}.
\label{f_fig03}}
\end{center}
\end{figure}

The matrix representation $\mathcal{D}$ is processed by a \textit{convolutional neural network} (CNN) \cite{LeCun:2015pmr}.
The network consists of a convolutional layer with 32 filters of size $3 \times 3$ followed by two fully connected layers
of sizes 12 and 4 with $\tanh$ activation.
Its four outputs $m_i(\mathcal{D})$ are combined with the regression prediction in \eref{es03a05} through a rectified linear unit (ReLU) as follows,
\beal{es03a06}
\hat{y} = \max \Big(
\omega^f_1 F(x_a)
+ \sum_{i=1}^{4} \omega^f_{2i}\, m_i(\mathcal{D})
+ \omega^f_0 ,\, 0
\Big) ~,~
\eea
where $\omega^f$ denotes the weights of the final layer.
The resulting architecture is illustrated in \fref{f_fig03}.

This \textit{wide and deep model} achieves $\langle |\epsilon| \rangle \simeq 0.9\%$ on the test set,
while the CNN alone achieves $\langle |\epsilon| \rangle \simeq 1.0\%$.
Through \eref{es03a04}, these predictions also provide estimates of the central charges of the corresponding
$4d$ $\mathcal{N}=1$ superconformal field theories.
Once trained, the models provide these estimates without repeating the extremization procedure for each toric diagram and corresponding toric Calabi-Yau 3-fold \cite{Krefl:2017yox}.
\\

\subsection{Machine Learning Regularization and Lasso}\label{svolc}

The regression analysis of \cite{Krefl:2017yox} was extended in \cite{Choi:2023rqg} to obtain interpretable approximate expressions
for the inverse minimum volume of Sasaki-Einstein base manifolds $Y$.
This was achieved through \textit{machine learning regularization} with an $L_1$ penalty used to retain only a small number
of non-zero regression coefficients.
The features for this machine learning model are constructed from $\{A, V, E, I_n\}$,
where the area $A = I + E/2 - 1$ follows from Pick's theorem.
The quantity $I_n$ counts the internal lattice points of the \textit{$n$-enlarged toric diagram}
$\Delta_n = \{ n \mathbf{w} ~|~ \mathbf{w} \in \Delta \}$ with $n = 1, \dots, 7$ and $I_1 = I$.

The analysis in \cite{Choi:2023rqg} uses four data sets. The data sets $S_{\text{1a}}$ and $S_{\text{1b}}$ were constructed
from all toric diagrams in a $5 \times 5$ lattice box and in a circle of radius $3.5$, respectively.
The larger data sets $S_{\text{2a}}$ and $S_{\text{2b}}$ were constructed from 300000 randomly chosen toric diagrams
in a $30 \times 30$ lattice box and in a circle of radius $15$, respectively.
After restricting each data set to unique combinations of the form $(1/V_{\min}, V, E, I)$,
 the four data sets were shown to contain 15327, 31324, 202015 and 201895 toric diagrams, respectively.

In \textit{polynomial regression} (PR), $\hat{y}$ is expressed as a linear combination of monomials $x_a$ of order 1 and 2 in these features.
In \textit{logarithmic regression} (LR), $\log \hat{y}$ is expressed as a linear combination of monomials of order 1 and 2 in the logarithms of the features
with $I_1$ and $I_2$ being excluded.
Regularization is implemented using the \textit{Least Absolute Shrinkage and Selection Operator}
(Lasso) \cite{Tibshirani:1996fxl}.
For a training set of $N_{\text{d}}$ toric Calabi-Yau 3-folds
$\mathcal{X}^j$, the polynomial regression coefficients minimize the loss function given by,
\beal{es03a07}
\mathcal{L}
= \frac{1}{2N_{\text{d}}}
\sum_{j=1}^{N_{\text{d}}}
\left( y^j - \hat{y}^j \right)^2
+ \alpha \sum_{a=1}^{N_x} |\overline{\beta}_a| ~,~
\eea
where $N_x$ is the number of regression features, $\overline{\beta}_a$ are the coefficients associated with the standardized features, and $\alpha$ controls the strength of the $L_1$ penalty. Unlike Ridge regularization, which uses the penalty $\alpha \sum_a \overline{\beta}_a^2$, Lasso can set coefficients exactly to zero \cite{Hastie:2009itz}.

\begin{figure}[ht!!]
\begin{center}
\resizebox{\hsize}{!}{%
\includegraphics[height=5cm]{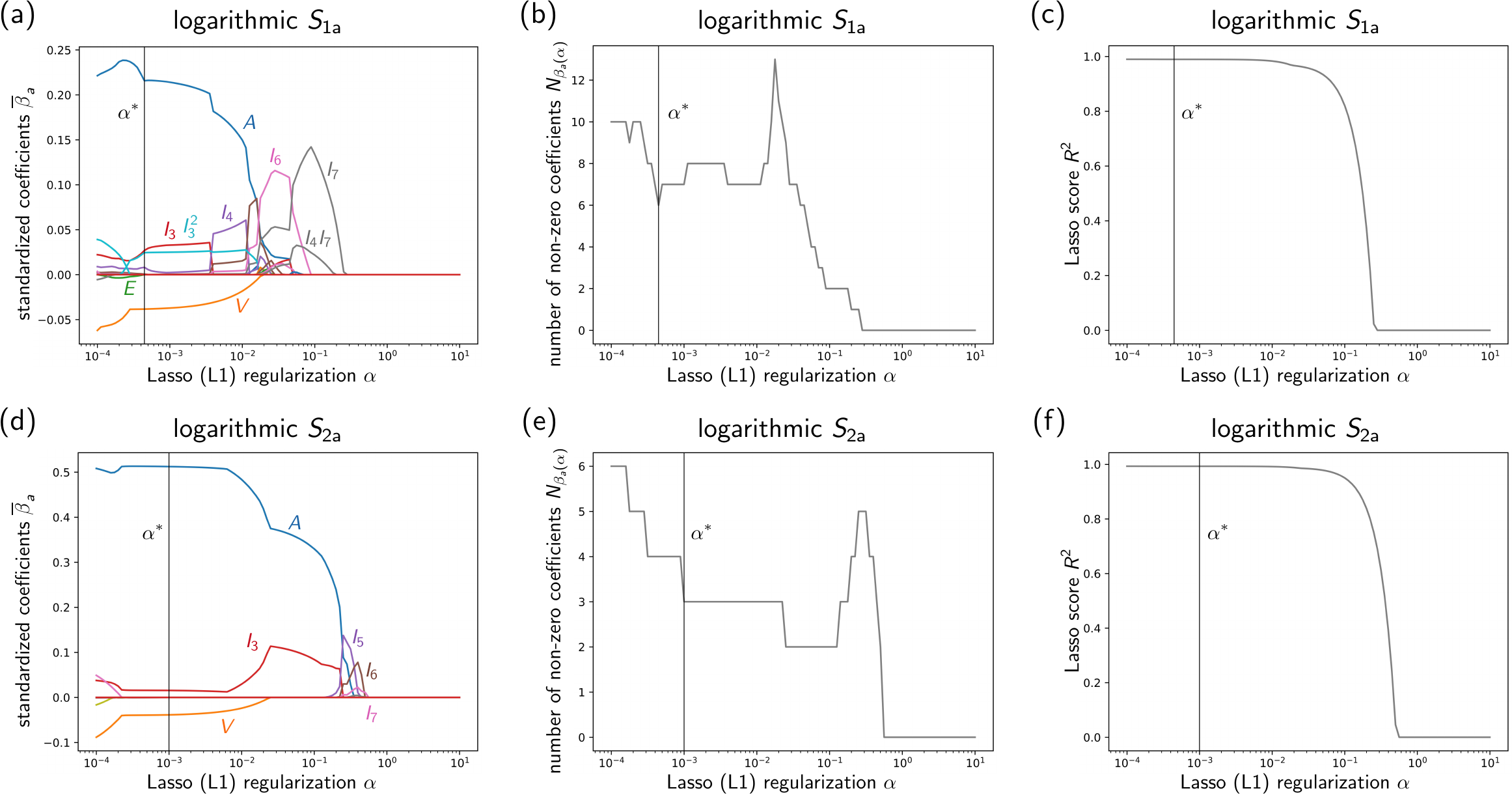}%
}
\caption{
Lasso regularized logarithmic regression on $S_{\text{1a}}$ (top) and $S_{\text{2a}}$ (bottom).
(a) and (d) show the standardized coefficients $\overline{\beta}_a(\alpha)$, (b) and (e) the number $N_{\beta_a(\alpha)}$ of non-zero coefficients,
and (c) and (f) the $R^2(\alpha)$-score.
The optimal regularization parameter $\alpha^*$ is indicated \cite{Choi:2023rqg}.
\label{f_fig04}}
\end{center}
\end{figure}

After training, the feature standardization is reversed to obtain
the coefficients $\beta_a$ in the approximate volume expressions.
The optimal regularization parameter $\alpha^*$ is selected by maximizing
$R^2(\alpha) - \lambda N_{\beta_a(\alpha)}/N_x$.
Here, $R^2(\alpha)$ is evaluated on the $20\%$ test data,
which are also used to select $\alpha^*$,
and $N_{\beta_a(\alpha)}$ counts the non-zero coefficients.
The hyperparameter $\lambda > 0$ controls the balance between predictive accuracy and the number of retained terms.
We illustrate in \fref{f_fig04}
the dependence of the coefficients, their non-zero count
and the $R^2$-score on $\alpha$.

\begin{table}[ht!!]
\centering
\setlength{\belowcaptionskip}{0pt}
\renewcommand{\arraystretch}{1.3}
\resizebox{\hsize}{!}{%
\begin{tabular}{|c|c|c|c|}
\hline
data set & $y = 1/V_{\min}$ & $\alpha^*$ & $R^2(\alpha^*)$
\\
\hline \hline
$S_{\text{1a}}$ & $\hat{y}_{\text{1a}}^{\text{PR}} = 1.28837 A - 0.71753 V + 0.07208 I_2 + 5.18969$ & 0.03548 & 0.98354 \\
$S_{\text{1b}}$ & $\hat{y}_{\text{1b}}^{\text{PR}} = 1.36089 A - 0.61041 V + 0.15561 I + 5.31028$ & 0.01995 & 0.98697 \\
\hline
$S_{\text{2a}}$ & $\hat{y}_{\text{2a}}^{\text{LR}} = 2.50772 A^{0.95411} V^{-0.21992} I_3^{0.02867}$ & 0.00112 & 0.99281 \\
$S_{\text{2b}}$ & $\hat{y}_{\text{2b}}^{\text{LR}} = 2.51288 A^{0.95322} V^{-0.21970} I_3^{0.02898}$ & 0.00112 & 0.99297 \\
\hline
\end{tabular}%
}%
\vspace{\abovecaptionskip}
\caption{
Approximate expressions for $y = 1/V_{\min}$ obtained using Lasso regularized polynomial regression (PR) and logarithmic regression (LR), 
together with the optimal regularization parameter $\alpha^*$ and the $R^2$-score on the test data \cite{Choi:2023rqg}.
\label{t_lasso}}
\end{table}

The resulting regression models have 3 or 6 non-zero coefficients in addition to the constant term.
\tref{t_lasso} lists four expressions with 3 non-zero coefficients
including the polynomial regression results for $S_{\text{1a}}$
and $S_{\text{1b}}$, and the logarithmic regression results for $S_{\text{2a}}$ and $S_{\text{2b}}$.
We see here that 
logarithmic regression gives higher $R^2$-scores than polynomial
regression on all four data sets.
It retains $6$, $6$, $3$ and $3$ non-zero coefficients for $S_{\text{1a}}$, $S_{\text{1b}}$, $S_{\text{2a}}$
and $S_{\text{2b}}$, respectively, while polynomial regression retains $3$ in each case.
The corresponding expected relative errors of the minimum volumes predicted by logarithmic regression are
$2.158\%$, $1.884\%$, $3.577\%$ and $3.579\%$, respectively.
For the larger random data sets $S_{\text{2a}}$ and $S_{\text{2b}}$, logarithmic regression yields expressions
that depend only on $A$, $V$ and $I_3$ with $R^2$-scores above $0.99$.
These interpretable and presentable expressions make the dependence on the toric diagram features explicit and can be used directly to estimate
the minimum volume from the toric diagram of the toric Calabi-Yau 3-fold \cite{Choi:2023rqg}.
\\

\section{Machine Learning Coamoeba and Toric Phases}\label{scoam}

The relation between the complex structure moduli of the mirror curve of the toric Calabi-Yau 3-fold
and the toric phases given by distinct brane tilings
is in general not well understood.
This is especially the case as the number $I+E-3$ of independent complex structure moduli grows \cite{Seong:2023njx} with the overall size of the toric diagram.
In this section, we review how this relation is studied using \textit{unsupervised machine learning} \cite{Seong:2023njx} and \textit{generative AI} \cite{Seong:2024wkt}
for the case of the cone over $F_0$.
We use the labels $\mathbf{c}$ for the complex structure moduli
and the phases 1, 2a and 2b introduced in section~\sref{sbackc} corresponding to the two toric phases of $F_0$.
\\

\subsection{Coamoeba Generation and Representation}\label{scoama}

In \cite{Seong:2023njx}, the coamoeba were obtained using a Monte Carlo method.
This involved a \textit{$\theta_x$-scan},
which starts from a random angle $\theta_{x_0} \in [0,2\pi)$ and a random number
$m_\epsilon \in [-\epsilon,\epsilon]$
that define $x_0 = e^{i\theta_{x_0} + m_\epsilon}$.
Every solution $y^*$ of $P(x_0, y) = 0$ then gives a point $(\theta_x^*, \theta_y^*) = (\theta_{x_0}, \arg(y^*))$.
We also have a \textit{$\theta_y$-scan}, which proceeds analogously, starting from a random angle $\theta_{y_0}$.
Both scans are performed for $N_\theta$ random values, where $\epsilon$ measures the thickness of the sampled coamoeba on $T^2$
and the \textit{density parameter} $N_\theta$ determines how densely it is resolved \cite{Seong:2023njx}.
The sampled points are assigned to a grid of $m_x \times m_y$ cells on $T^2$ to form the \textit{coamoeba matrix} $\mathbf{x}$.
Its components are $x_{ij} = 1$ if at least one point $(\theta_x^*, \theta_y^*)$ lies in the grid cell $(i,j)$ and $x_{ij} = 0$ otherwise.
Concatenating its rows gives the \textit{coamoeba vector}
$\mathbf{x} \in \mathbb{R}^d$ with $d = m_x m_y$ \cite{Seong:2023njx, Seong:2024wkt}.

For $F_0$,
the work in \cite{Seong:2023njx} 
considers complex structure moduli $c_a = c_{a1} + i c_{a2}$ with $c_{ab} \in \{0, \pm 3, \pm 6, \pm 9\}$ and $c_a \neq 0$.
This gives $N = 2304$ labels $\mathbf{c}$ for coamoeba.
With $\epsilon = 5$, $N_\theta = 2000$ and $m_x = m_y = 63$, the corresponding coamoeba are represented by vectors $\mathbf{x}_a \in \mathbb{R}^d$ with $d = 3969$, where $a = 1, \dots, N$ \cite{Seong:2023njx}.
\\

\subsection{Principal Component Analysis and Phase Diagrams}\label{scoamb}

The coamoeba vectors from section \sref{scoama} are projected to a lower-dimensional phase space using \textit{principal component analysis} (PCA)
\cite{pearson1901liii}.
The variance of their projections onto a unit vector $\mathbf{e}$ is given by $\mathbf{e}^\top \mathbf{S}\, \mathbf{e}$
with the \textit{covariance matrix} taking the following form, 
\beal{es04a01}
\mathbf{S} = \frac{1}{N-1} \sum_{a=1}^{N}
\left(\mathbf{x}_a - \langle \mathbf{x} \rangle\right)
\left(\mathbf{x}_a - \langle \mathbf{x} \rangle\right)^\top ~,~
\eea
where $\langle \mathbf{x} \rangle$ is the mean coamoeba vector. 
Maximizing the projected variance under the constraint $\mathbf{e}^\top \mathbf{e} = 1$ leads to the eigenvalue equation
and the projected coordinates given by, 
\beal{es04a02}
\mathbf{S} \, \mathbf{e}_k = \lambda_k \, \mathbf{e}_k 
~,~
\eea
and
\beal{es04a02b}
z_{ka} = \mathbf{e}_k^\top
\left( \mathbf{x}_a - \langle \mathbf{x} \rangle \right) ~,~
\eea
respectively.
Here, 
the coordinates $z_{ka}$ have variance $\lambda_k$ with $\lambda_1 \geq \lambda_2 \geq \dots \geq 0$.
The first $m$ eigenvectors known as the \textit{principal components}
span the $m$-dimensional subspace of maximal variance.
The corresponding \textit{proportional variances} are given by $\lambda_k^* = \lambda_k / \sum_j \lambda_j$.

\begin{figure}[ht!!]
\begin{center}
\resizebox{0.85\hsize}{!}{%
\includegraphics[height=5cm]{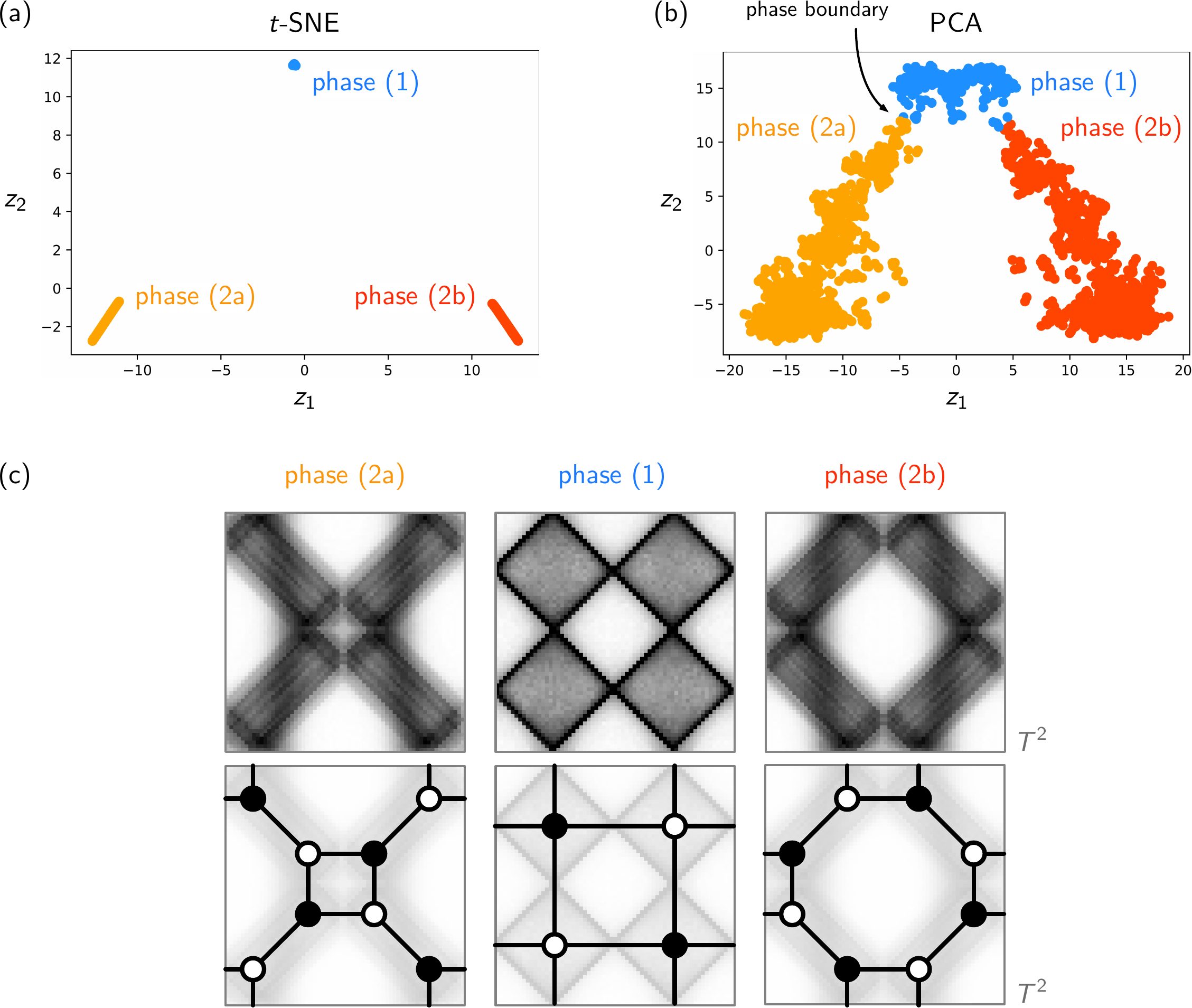}%
}
\caption{
(a) The $m=2$ $t$-SNE phase diagram for $F_0$
with clusters corresponding to phases 2a, 1 and 2b
containing $1004$, $297$ and $1003$ coamoeba, respectively.
(b) The corresponding phase boundaries in the $m=2$
PCA phase diagram.
(c) The averaged coamoeba with the brane tilings
of toric phases II, I and II, respectively
(figure from \cite{Seong:2023njx}).
\label{f_fig05}}
\end{center}
\end{figure}

For $m = 2$ in the case of $F_0$, 
the plane given by $(z_1, z_2)$ is interpreted as a \textit{phase diagram} for the toric Calabi-Yau 3-fold.
Each point in the phase diagram represents a coamoeba for a specific choice of complex structure moduli
whose skeleton graph can be identified with a brane tiling on $T^2$ as discussed in section \sref{sbackc}.
Clusters of points are expected to correspond to toric phases as proposed in \cite{Seong:2023njx}.
For $F_0$, we have $\lambda_1^* = 17.18\%$ and $\lambda_2^* = 6.88\%$,
and the projected points on the phase diagram lie along an arch containing three clusters as shown in \fref{f_fig05}(b) \cite{Seong:2023njx}.
\\

\subsection{$t$-SNE, Phase Boundaries and Seiberg Duality}\label{scoamc}

The clusters and their boundaries in the coamoeba phase diagram are identified in \cite{Seong:2023njx} using
\textit{$t$-distributed stochastic neighbor embedding} ($t$-SNE) \cite{van2008visualizing}, which maps the coamoeba
vectors $\mathbf{x}_a$ to points $\mathbf{z}_a \in \mathbb{R}^m$ by matching their pairwise similarities.
Originally, pairwise similarities are described by Gaussian conditional probabilities given by,
\beal{es04a02a}
p_{b|a}
= \frac{
\exp\left[-\|\mathbf{x}_a-\mathbf{x}_b\|^2/(2\sigma_a^2)\right]
}{
\sum_{\ell \neq a}
\exp\left[-\|\mathbf{x}_a-\mathbf{x}_\ell\|^2/(2\sigma_a^2)\right]
}
~,~
\eea
and their symmetrized form given by, 
\beal{es04a02aa}
p_{ab} = \frac{p_{b|a}+p_{a|b}}{2N}
~,~
\eea
where $b \neq a$, $p_{a|a}=0$ and $N$ is the number of coamoeba vectors.

The Gaussian width $\sigma_a$ is chosen separately for each coamoeba vector $\mathbf{x}_a$ so that the conditional distribution
$P_a = \{p_{b|a}\}_{b \neq a}$ has a prescribed \textit{perplexity}, which is defined by,
\beal{es04a02c}
\operatorname{Perp}(P_a) = 2^{H(P_a)}
~,~
\eea
where
\beal{es04a02bb}
H(P_a) = -\sum_{b \neq a} p_{b|a}\log_2 p_{b|a}
~,~
\eea
is the Shannon entropy \cite{van2008visualizing}.
For a uniform distribution over $K$ neighbors, the perplexity equals $K$, which motivates its interpretation as an effective number of neighbors.
The chosen perplexity therefore controls the neighborhood size used to characterize local similarities 
while the individual widths $\sigma_a$ adapt to the density of the coamoeba vectors.

In the lower-dimensional representation, the similarities are modeled by a $t$-distribution with one degree of freedom given by
$q_{ab} \propto (1 + \|\mathbf{z}_a - \mathbf{z}_b\|^2)^{-1}$ with $q_{aa}=0$ and normalization $\sum_{a \neq b}q_{ab}=1$.
The coordinates $\mathbf{z}_a$ are then optimized by minimizing the Kullback-Leibler divergence
$\sum_{a \neq b}p_{ab}\log(p_{ab}/q_{ab})$.
This favors an embedding in which coamoeba with large pairwise
similarities remain close 
while the heavier tails of the $t$-distribution allow dissimilar groups to separate \cite{van2008visualizing}.

With a perplexity of $250$, the $m = 2$ \textit{$t$-SNE phase diagram} for $F_0$ in \fref{f_fig05}(a) consists of three disconnected clusters
$S_p$ of sizes $|S_{\text{(2a)}}| = 1004$, $|S_{\text{(1)}}| = 297$ and $|S_{\text{(2b)}}| = 1003$ \cite{Seong:2023njx}.
The averaged coamoeba of these clusters shown in \fref{f_fig05}(c) correspond to the brane tilings of the two known toric phases of $F_0$ 
with phase 1 corresponding to toric phase I, and phases 2a and 2b to toric phase II.
Transferring these cluster assignments to the PCA phase diagram in \fref{f_fig05}(b) then identifies the \textit{phase boundaries} associated with Seiberg duality \cite{Seong:2023njx} between toric phases.

In order to relate this clustering of toric phases to the complex structure moduli, 
a \textit{logistic regression} model \cite{Hastie:2009itz} is trained on a random $80\%$ of the labels with log odds linear in the rescaled complex structure moduli $c_{ab}/6.06$.
The coefficients of $c_{11}$ have by far the largest magnitudes for $S_{\text{(2a)}}$ and $S_{\text{(2b)}}$ and have opposite signs,
which provides evidence that the sign of $c_{11}$ distinguishes the phases for $F_0$ within the range of complex structure moduli studied in \cite{Seong:2023njx}.
We can summarize this empirical finding as follows:
\beal{es04a03}
\ba{lll}
\text{phase 1} & \text{if $c_{11} = 0$}
& \text{(toric phase I)} ~,
\\
\text{phase 2a} & \text{if $c_{11} < 0$}
& \text{(toric phase II)} ~,
\\
\text{phase 2b} & \text{if $c_{11} > 0$}
& \text{(toric phase II)} ~,
\ea
\eea
for $c_a \neq 0$.\footnote{
We follow the phase convention of \cite{Seong:2023njx}. 
}
The clusters of coamoeba in the phase diagram follow \eref{es04a03} up to a few exceptions.
This empirical relation motivates the interpretation of $c_{11}$ as an \textit{order parameter} of the phase diagram for $F_0$ 
as first discussed in \cite{Seong:2024wkt}.
\\

\subsection{Generative AI: Conditional Variational Autoencoders}\label{scoamd}

In \cite{Seong:2024wkt}, a \textit{conditional variational
autoencoder} (CVAE) \cite{kingma2013auto, sohn2015learning}
is trained to generate the coamoeba $\mathbf{x}$ for a given label $\mathbf{c}$.
This allows coamoeba to be generated more efficiently
at closely spaced values of the complex structure moduli $\mathbf{c}$.
The CVAE models the \textit{marginal likelihood}
given by, 
\beal{es04a04}
p(\mathbf{x}|\mathbf{c})
= \int_L p_\theta(\mathbf{x}|\mathbf{z},\mathbf{c})
\, p(\mathbf{z}) \, \ud\mathbf{z} ~,~
\eea
where the \textit{latent vector} $\mathbf{z} \in \mathbb{R}^{64}$ of the \textit{latent space}
$L$ captures features of the coamoeba that are not represented by the label $\mathbf{c}$.
Its standard normal \textit{prior} is of the form,
\beal{es04a04b1}
p(\mathbf{z}) = \prod_k \mathcal{N}(z_k; 0, 1)
~,~
\eea
and the likelihood given by,
\beal{es04a04b2}
p_\theta(\mathbf{x}|\mathbf{z},\mathbf{c}) = \prod_{i,j} \hat{x}_{ij}^{\,x_{ij}} (1 - \hat{x}_{ij})^{1 - x_{ij}}
~,~
\eea
is a product of Bernoulli distributions.
The \textit{decoder}, which is a neural network with parameters $\theta$, computes the probability $\hat{x}_{ij}$ that the coamoeba
occupies the grid cell $(i,j)$ in the fundamental domain of $T^2$.

The posterior distribution of $\mathbf{z}$ obtained from Bayes' theorem involves the same intractable integral over $L$ as in \eref{es04a04}.
It is approximated by,
\beal{es04a04b3}
q_\phi(\mathbf{z}|\mathbf{x},\mathbf{c}) = \prod_k \mathcal{N}(z_k; \mu_k, \sigma_k^2)
~,~
\eea
whose means and variances are computed by the \textit{encoder},
which is a neural network with parameters $\phi$.
Jensen's inequality then gives the \textit{evidence lower bound} (ELBO) \cite{kingma2013auto} of the following form,
\beal{es04a05}
&& \log p(\mathbf{x}|\mathbf{c})
\geq \mathbb{E}_{q_\phi}
\big[ \log p_\theta(\mathbf{x}|\mathbf{z},\mathbf{c}) \big]
- D_{\text{KL}}\left(
q_\phi(\mathbf{z}|\mathbf{x},\mathbf{c})
\,\|\, p(\mathbf{z}) \right) ~.~
\eea
The ELBO is used as the loss function.
It consists of the binary cross-entropy of $\mathbf{x}$ and $\hat{\mathbf{x}}$, averaged over
$q_\phi(\mathbf{z}|\mathbf{x},\mathbf{c})$, as the \textit{reconstruction loss},
together with the Kullback-Leibler divergence $\frac{1}{2} \sum_k ( \mu_k^2 + \sigma_k^2 - \log \sigma_k^2 - 1 )$, which regularizes the latent space.
The expectation is estimated by evaluating the decoder at the \textit{reparameterized} latent vector
$z_k = \mu_k + \sigma_k \varepsilon_k$,
with $\varepsilon_k \sim \mathcal{N}(0,1)$.
This reparameterization is differentiable in $\phi$, which
allows the gradients to be computed by backpropagation \cite{kingma2013auto, sohn2015learning}.

For the generation of coamoeba for $F_0$ in \cite{Seong:2024wkt}, the encoder takes a $5 \times 64 \times 64$ tensor as input.
This consists of the $64 \times 64$ coamoeba matrix based on the conventions used in \cite{Seong:2024wkt}
together with the four components of the complex structure moduli label $\mathbf{c}$ as constant channels.
Four convolutional layers, followed by fully connected linear layers, map this input to the means $\mu_k$ and logarithmic variances
$\log \sigma_k^2$ of the approximate posterior distribution.
The decoder combines the latent vector $\mathbf{z}$ with the label $\mathbf{c}$ and uses four convolutional layers, with a sigmoid
activation in the final layer, to generate the $64 \times 64$ probability map $\hat{x}_{ij} \in [0,1]$, which gives the \textit{generated coamoeba} $\hat{\mathbf{x}}$ \cite{Seong:2024wkt}.
After training on the $2304$ coamoeba of $F_0$ for $1000$ epochs with batches of $32$, the decoder generates coamoeba for any label within the range of the training data \cite{Seong:2024wkt}.
With a suitable fixed latent vector $\mathbf{z}$, the generated coamoeba have sharp boundaries, whereas other choices give more spread out probability maps. 

\begin{figure}[ht!!]
\begin{center}
\resizebox{0.95\hsize}{!}{%
\includegraphics[height=5cm]{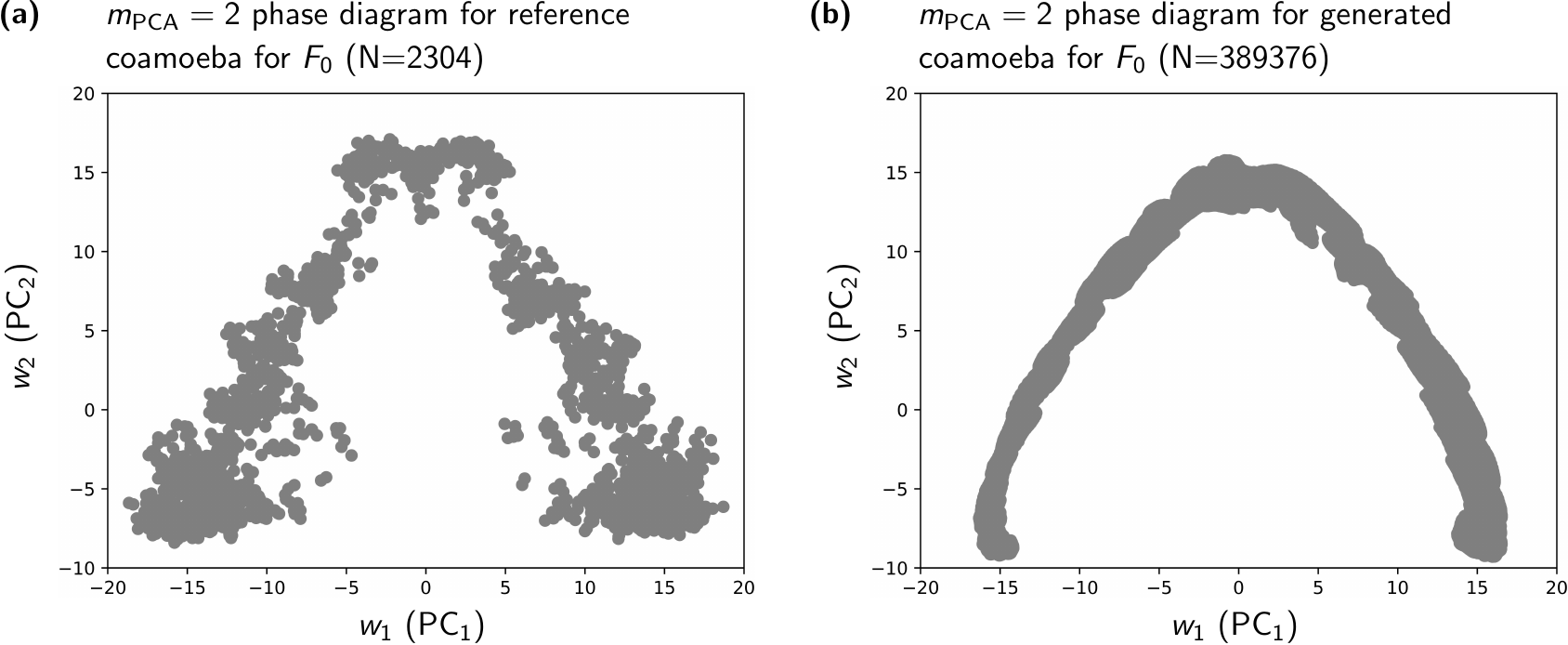}%
}
\caption{
The $m=2$ PCA phase diagrams for $F_0$ constructed from
(a) the $N=2304$ coamoeba of \cite{Seong:2023njx}
and (b) the $N=389376$ coamoeba generated by the CVAE.
The coordinates $w_1$ and $w_2$ are along the first two principal components \cite{Seong:2024wkt}.
\label{f_fig06}}
\end{center}
\end{figure}

The trained CVAE was used to generate $N = 389376$ coamoeba at $c_{ab} \in \{0, \pm 0.5, \pm 1.0, \dots, \pm 6.0\}$ with $c_a \neq 0$.
Applying PCA to these generated coamoeba gives the \textit{near-continuous phase diagram} for $F_0$ as shown in \fref{f_fig06}(b) with a much denser distribution
of points than for the $2304$ coamoeba in \fref{f_fig06}(a) \cite{Seong:2024wkt}.
For a fixed latent vector $\mathbf{z}$ and with the order parameter
$t = c_{11}$, the work in \cite{Seong:2024wkt} defines
\textit{phase paths} along which only $c_{11}$ varies in $\mathbf{c}$.
The phase paths are given by,
\beal{es04a06}
\rho_{(c_{12}, c_{21}, c_{22})}(t) =
\big( w_1(\hat{\mathbf{x}}), w_2(\hat{\mathbf{x}}) \big)
\big|_{\mathbf{c} = (t, c_{12}, c_{21}, c_{22})} ~,~
\eea
where $w_1$ and $w_2$ are the coordinates of the generated
coamoeba $\hat{\mathbf{x}}$ along the first two principal components,
analogous to the coordinates $z_1$ and $z_2$ introduced in section \sref{scoamb}.
Phase paths such as $\rho_{(-9,-3,-3)}(t)$ and $\rho_{(+6,+3,-3)}(t)$ connect the toric phases of $F_0$ as described in \cite{Seong:2024wkt}.
Sampling these paths at arbitrarily small intervals of $t$ gives a near-continuous representation of how 
the skeleton graph of the coamoeba, the corresponding brane tiling and as a result 
the D5- and NS5-branes on $T^2$ change from one configuration to another across transitions corresponding to Seiberg duality \cite{Seong:2024wkt}.
\\

\section{Conclusions and Outlook}\label{sconc}

In this article, we reviewed applications of machine learning to toric Calabi-Yau 3-folds and their associated
$4d$ $\mathcal{N}=1$ gauge theories given by brane tilings.
Regression and convolutional neural networks (CNNs) can be used to predict the minimum volumes of
Sasaki-Einstein base manifolds and the corresponding central charges without a separate volume minimization for each prediction
as first shown in \cite{Krefl:2017yox}.
Lasso regularization yields interpretable approximate expressions for the inverse minimum volume in terms of a few features
of the toric diagram as shown in \cite{Choi:2023rqg}.

For the cone over $F_0$, unsupervised machine learning techniques can be used to organize coamoeba projections of the mirror curve of the toric Calabi-Yau 3-fold into phase diagrams.
The clusters of coamoeba in the phase diagrams are associated with the known toric phases of the $4d$ $\mathcal{N}=1$ theories as first shown in \cite{Seong:2023njx}.
A conditional variational autoencoder (CVAE) can be trained to generate coamoeba as the complex structure moduli in the mirror curve are varied, which allows for a near-continuous scan of the phase diagrams
and for tracing out phase paths across phase boundaries associated with Seiberg duality \cite{Seong:2024wkt}.

Further work could investigate the geometric origin of the approximate volume formulas and extend the coamoeba
analysis to other toric Calabi-Yau 3-folds with more complex structure moduli and toric phases \cite{Choi:2023rqg, Seong:2023njx, Hanany:2012hi, Hanany:2012vc, Bianchi:2014qma, Kho:2026geo, Lee:2026avt, Lee:2026tju, Seong:2026kcx}.
Understanding the latent spaces of trained generative AI models and developing methods to extract brane tilings directly
from coamoeba would also help relate the generated coamoeba more directly to the associated $4d$ $\mathcal{N}=1$ gauge theories \cite{Seong:2024wkt}.

These methods may also be extended to toric Calabi-Yau 4-folds,
for which the minimum volumes of the Sasaki-Einstein base manifolds
were studied in \cite{He:2017gam, Bao:2024nyu}. 
The family of $2d$ $(0,2)$ theories on D1-branes probing toric Calabi-Yau 4-folds
is given by brane brick models \cite{Franco:2015tna, Franco:2015tya, Franco:2016nwv, Franco:2016qxh, Franco:2016fxm, Franco:2022gvl, Franco:2022isw, Kho:2023dcm, Franco:2023tyf, Ghim:2025zhs, Carcamo:2025shw, Ghim:2026fen, Kwon:2026stu}. 
They provide a further setting in which machine learning techniques could be used to study the Calabi-Yau geometry and the organization
of gauge theory phases.
\\

\section*{Acknowledgments}

R.-K. S. is grateful to Eugene Choi, Yang-Hui He, Daniel Krefl and Shing-Tung Yau
for the wonderful collaborations on which much of this article is based.
He also thanks the organizers of ``Calabi-Yau at 50: Legacy and Future'' for the opportunity to present the work reviewed here.
He is supported by an Outstanding Young Scientist Grant (RS-2025-00516583) of the National Research
Foundation of Korea (NRF). He is also partly supported by the BK21 Program (“Next Generation Education Program for Mathematical Sciences”, 4299990414089) funded by the Ministry of Education in Korea and the National Research Foundation of Korea (NRF).
\textit{The author used AI tools (OpenAI ChatGPT and Anthropic Claude) to assist with editing the manuscript. 
He takes full responsibility for the content of this paper.}
\\


\bibliographystyle{JHEP}
\bibliography{mybib}

\address{
Department of Mathematical Sciences, and
Department of Physics,\\
Ulsan National Institute of Science and Technology,\\
50 UNIST-gil, Ulsan 44919, South Korea\\
\email{seong@unist.ac.kr}\\
}

\end{document}